\documentclass[journal]{IEEEtran}
\usepackage[T1]{fontenc}
\usepackage{cite}
\usepackage{amsmath,amssymb,amsthm}
\usepackage{graphicx}
\usepackage{booktabs}
\usepackage{multirow}
\usepackage{array}
\usepackage[table]{xcolor}
\usepackage{tikz}
\usetikzlibrary{positioning,arrows.meta,calc}
\usepackage{microtype}
\usepackage{algorithm}
\usepackage{algpseudocode}
\usepackage{url}
\usepackage[hidelinks]{hyperref}

\definecolor{cBlue}{HTML}{257DE0}
\definecolor{cOrange}{HTML}{F47230}
\definecolor{cAqua}{HTML}{00B894}
\definecolor{cYellow}{HTML}{F2A600}
\definecolor{cInk}{HTML}{191919}
\definecolor{cInkII}{HTML}{666666}
\definecolor{cPanel}{HTML}{F4F6F9}
\newtheorem{proposition}{Proposition}
\newcommand{\ECR}{ECR}

\begin{document}
\bstctlcite{IEEEexample:BSTcontrol}

\title{Where Can AV2 Entropy Coding Still Improve?\\ An Exact-Replay Analysis}

\author{Haisheng~Fu,
        Jie~Liang$^{*}$,
        and~Jingning~Han%
\thanks{This work has been submitted to the IEEE for possible publication. Copyright may be transferred without notice, after which this version may no longer be accessible.}%
\thanks{This work was supported by the Natural Sciences and Engineering Research Council of Canada (RGPIN-2020-04525) and the Google Chrome University Research Program. Computations were performed on the Nibi cluster of the Digital Research Alliance of Canada. $^{*}$Corresponding author: Jie~Liang.}%
\thanks{Haisheng~Fu is with the Electrical and Computer Engineering Department, The University of British Columbia, Vancouver, BC, Canada (e-mail: haisheng.fu@ubc.ca). Jie~Liang is with the School of Electronic Science and Technology, Eastern Institute of Technology, Ningbo, China (e-mail: jliang@eitech.edu.cn). Jingning~Han is with Google LLC, Mountain View, CA, USA (e-mail: jingning@google.com).}%
}

\markboth{Preprint}%
{Where Can AV2 Entropy Coding Still Improve?}

\maketitle

\begin{abstract}
AV2 codes most of its syntax with adaptive multi-symbol arithmetic coding, where each context keeps a cumulative distribution function (CDF) that starts from default tables, adapts after every symbol and is inherited from frame to frame. As these models mature, remaining gains are hard to locate. We answer this question with an exact counterfactual replay: an instrumented AV2 decoder records every coded symbol with its context, and a replay engine re-simulates the CDFs, including their inheritance between frames, for hundreds of alternative designs without re-encoding. The replay reproduces the decoder state bit-exactly and predicts the size of real encodes to within 0.15 percentage points. On 1080 bitstreams of the AV2 common test conditions, the adaptation rule and the context hand-off between frames are close to saturation for the rules we tested: an adaptation rule selected from 453 alternatives gives no measurable rate reduction on held-out source contents, and AV1-style adaptation would cost about 0.4\%. A cold-start law explains where trained start tables help, and a hindsight-bias law shows that per-frame oracle bounds overstate the start-state headroom. Most of the redundancy we identified lies outside the adaptive models. One fifth of all bits are coded in bypass mode, coefficient signs alone take 12--14\%, and frame headers take up to one third of small, low-rate streams. At fixed encoder decisions, causal, parse-independent coding of headers, signs, bypass elements and start states, with a concrete header syntax, saves an estimated 0.38\%, 0.63\% and 0.83\% BD-rate in all-intra, random-access and low-delay coding.
\end{abstract}


\section{Introduction}
\IEEEPARstart{E}{ntropy} coding is the last stage of a video codec. It turns the decisions of the encoder, such as partitions, prediction modes, motion vectors and transform coefficients, into bits, and its efficiency depends on how well it predicts the probability of each symbol. Every generation of standards has refined this prediction. CABAC in H.264/AVC introduced context-adaptive binary arithmetic coding~\cite{marpe2003cabac}, HEVC streamlined it for throughput~\cite{sze2012cabac,sole2012coef,sze2014hevcentropy}, and VVC added two-rate probability estimators and richer contexts~\cite{schwarz2021vvc,alshin2013prob}. The codecs of the Alliance for Open Media (AOMedia) moved from the frame-level backward adaptation of VP9~\cite{mukherjee2013vp9} to the per-symbol adaptation of multi-symbol cumulative distribution functions (CDFs) in AV1~\cite{valin2016daala,derivaz2019av1spec,han2021av1}. AV2, released by AOMedia in 2026~\cite{av2spec}, refines this scheme further with context-dependent adaptation rates, new contexts and parity hiding~\cite{nalci2026av2}.

As the probability models mature, each further gain is harder to find, and the designers of AV2 extensions, of a future AV3 and of the codecs beyond VVC~\cite{itu2026cfp} have to decide where effort can still pay off. The literature gives them little guidance. Tool papers report how much a tool gains over a codec without it~\cite{nalci2026av2,schwarz2021vvc}, and codec comparisons rank complete encoders~\cite{ohm2012comparison,grois2016comparison,laude2019comparison}; neither tells how close an entropy coder is to what a causal decoder could achieve, or which part of the bitstream still carries redundancy. We therefore ask three questions. Given AV2's contexts, how much could a better adaptation rule, start state or context hand-off still save? How far do the oracle bounds that are commonly used to estimate such headroom overstate it, and why? And where outside the probability model are bits still spent without need, and how many of them can a practical decoder recover?

Answering these questions requires evaluating hundreds of entropy-coding variants on the full test conditions, and re-encoding is not an option: at the settings of the common test conditions (CTC)~\cite{aomctc}, the AV2 reference encoder needs on the order of one core-hour per 1080p frame, and the 1080 anchor bitstreams of this study alone took about 15\,600 core-hours. Oracle bounds are cheap, but an oracle that fits a model to the very data it codes always looks better than any decoder can be, and the size of this effect has not been quantified.

Our approach rests on a simple observation: if the decisions of the encoder are held fixed, a change of the entropy coder changes only the rate, never the reconstruction, and the rate of any variant follows from running its probability model on the decoded symbols. We built such an exact counterfactual replay (\ECR) for AV2. It reproduces the CDF state of the AV2 decoder bit-exactly, agrees with real encodes to within 0.15 percentage points of the bitstream size, and evaluated 453 alternative adaptation rules on the 1080 bitstreams in 31 core-hours, about 0.2\% of the time needed to encode them once. For the bits that AV2 does not code with CDFs, we measure the exact cost of the frame headers and model-based costs of the bypass bits and coefficient signs.

\begin{figure}[t]
\centering
\includegraphics[width=\columnwidth]{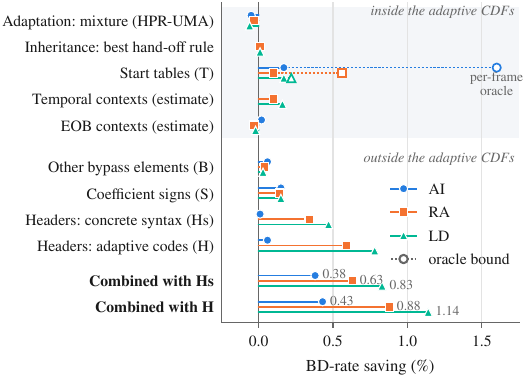}
\caption{Remaining redundancy of AV2 entropy coding: estimated BD-rate saving of each mechanism studied in this paper, per configuration (negative values are losses). Filled markers are causal schemes that a decoder can implement, evaluated by exact replay (adaptation, inheritance, start tables), exact bit counts (Hs, a concrete header syntax), ideal code lengths (B, S and H, an idealized adaptive header code) or conditional code lengths (estimates); hollow markers are a hindsight oracle.}
\label{fig:map}
\end{figure}

Fig.~\ref{fig:map} summarizes the answers. For AV2's contexts, an adaptation rule selected from 453 alternatives gives no measurable rate reduction on held-out source contents, and the hand-off of context state between frames is as good as every alternative we tried. Start tables trained for the operating point recover 0.10--0.17\%, much less than per-frame oracles suggest, because a large part of the oracle gain is a hindsight artifact. Most of the redundancy we identified lies outside the CDFs: in the fifth of all bits that AV2 codes in bypass mode, above all the coefficient signs, and in the frame headers of small, low-rate streams. At fixed encoder decisions, tools that a decoder can implement are estimated to save 0.38\%, 0.63\% and 0.83\% BD-rate in the all-intra (AI), random-access (RA) and low-delay (LD) configurations with a concrete header syntax, and 0.43\%, 0.88\% and 1.14\% with idealized adaptive header codes.

Replaying symbol statistics is not new in itself: context initializations and adaptation parameters of recent standards are typically derived from statistics collected from encoders~\cite{schwarz2021vvc,nalci2026av2}. What is new here is how replay is used and validated. We replay the complete multi-frame context state of an AV1-family codec, verify it bit-exactly against the decoder and against real encodes, and use it as an audit instrument with held-out selection rather than as a training tool. We separate the achievable headroom from oracle artifacts with a closed-form law, and we cover every part of the bitstream (adaptive symbols, bypass bits and headers) under explicit rules for gains that a decoder can realize. The contributions are:
\begin{enumerate}
\item an exact replay methodology for AV2, checked against every logged CDF state (no mismatch in 1080 traces) and against 192 real encodes;
\item an audit of 1080 CTC bitstreams that covers the adaptation rule (453 alternatives, AV1-style and other classical rules, and several oracles), the start state, the hand-off of context state between frames, temporal contexts, bypass-coded elements, coefficient signs and header syntax, with leave-one-content-out training throughout;
\item two analytical results with derivations, a cold-start law and a hindsight-bias law, which together with a known mixture-regret bound explain the measurements;
\item admissible tools and design guidance for AV2 extensions and future codecs, including a concrete header syntax, boundary-aware parse-independent sign coding, adaptive contexts for bypass elements and operating-point-aware start tables.
\end{enumerate}

\section{Related Work}\label{sec:related}

\subsection{Arithmetic Coding and Context Modeling}
An entropy coder approaches the Shannon bound~\cite{shannon1948} only as far as its probability model is accurate. Arithmetic coding~\cite{rissanen1979arith,witten1987arith,moffat1998arith} removed the one-bit floor of Huffman codes~\cite{huffman1952} and separated the coder from the model, which made adaptive modeling practical. The Q-coder~\cite{pennebaker1988qcoder} paired it with simple state machines; CALIC~\cite{wu1997calic}, LOCO-I/JPEG-LS~\cite{weinberger2000loco} and EBCOT in JPEG~2000~\cite{taubman2000ebcot} showed how much careful context design is worth; and text compression went further, from prediction by partial matching~\cite{cleary1984ppm} to the mixing of many models~\cite{mahoney2005mixing,mattern2012mixing}. Video decoders must process many millions of symbols per second, so video codecs use far simpler models.

\subsection{Entropy Coding in Video Coding Standards}
CABAC~\cite{marpe2003cabac} binarizes every syntax element and codes the bins with adaptive binary contexts whose probabilities follow a finite-state machine. HEVC kept this design and improved its throughput and its coefficient coding~\cite{sze2012cabac,sole2012coef,sze2014hevcentropy}, and probability interval partitioning explored a parallel alternative~\cite{marpe2010pipe}. VVC replaced the state machine by two estimators with different window sizes, configured per context~\cite{schwarz2021vvc,alshin2013prob,bross2021vvc}, and the AVS standards developed their own context-adaptive coders~\cite{ma2015avs2,zhang2019avs3}. On the AOMedia side, VP9 adapted its probabilities once per frame from symbol counts~\cite{mukherjee2013vp9}. AV1 adopted the multi-symbol arithmetic coder of Daala~\cite{valin2016daala}, whose 15-bit CDFs adapt after every symbol at a rate that depends on how often the context has been used~\cite{derivaz2019av1spec,chen2018av1,han2021av1}. AV2 keeps this architecture and adds a probability adaptation rate adjustment (PARA) with trained, context-dependent rates, new coefficient and mode contexts, and parity hiding~\cite{nalci2026av2,av2spec,avm}. These works report the gain of each tool; we ask how much an AV2 bitstream could still shrink without changing what is coded.

\subsection{Probability Estimation and Universal Coding}
Adaptive entropy coding is sequential probability estimation. The Krichevsky--Trofimov estimator~\cite{kt1981}, the minimum description length principle~\cite{rissanen1978mdl,rissanen1984} and the theory of minimax regret~\cite{shtarkov1987,clarke1990bayes} bound the cost of learning a stationary source at about $\frac{k-1}{2}\log_2 n$ bits for $n$ symbols over an alphabet of size $k$. Context-tree weighting~\cite{willems1995ctw}, universal prediction~\cite{merhav1998universal} and the tracking of the best expert~\cite{herbster1998tracking,cesabianchi2006} extend such guarantees to mixtures of models and to sources whose statistics change. We use this theory~\cite{cover2006} to explain why AV2's estimator leaves little to more elaborate rules and to quantify the bias of hindsight oracles.

\subsection{Learned Entropy Models}
Neural networks can predict symbol probabilities much better than hand-designed contexts. In hybrid codecs they have been used to code intra modes~\cite{song2017nnac}, residuals~\cite{ma2020cnnac} and transform indices~\cite{puri2017cnn}. In learned image and video compression, hyperpriors and autoregressive context models are central to the gains~\cite{balle2018hyperprior,minnen2018joint,lu2019dvc,li2021dcvc}. They cost orders of magnitude more computation per symbol than a CDF update; our analysis is restricted to the causal, low-complexity modeling that a standard decoder can afford.

\subsection{Initialization, Signs and Headers}
In AVC, HEVC and VVC, every context is initialized from a linear function of the slice QP~\cite{marpe2003cabac,sze2012cabac}. AV2 initializes the coefficient CDFs from four tables indexed by the qindex range and all other CDFs from a single table~\cite{av2spec}. Coefficient signs are hard to compress. HEVC hides one sign per coefficient group in the parity of the levels~\cite{clare2011sdh}, and sign prediction, explored for the successors of HEVC and adopted in the enhanced compression model beyond VVC, guesses signs from the discontinuity at the block boundary~\cite{henry2016signpred,coban2021ecm}. Header overhead was reduced in AVC, HEVC and VVC by parameter sets, picture headers and adaptation parameter sets~\cite{wenger2003h264ip,sjoberg2012hls,wang2021hls}. AV2 provides a multi-frame header that can carry the frame size, the deblocking on/off flags and the segmentation parameters of several frames~\cite{av2spec}. We measure what these mechanisms can still save in AV2 when parsing must not depend on the reconstruction.

\subsection{Analyses of Codec Efficiency}
Efficiency comparisons~\cite{ohm2012comparison,grois2016comparison,nguyen2018future,laude2019comparison}, complexity analyses~\cite{bossen2012complexity,pakdaman2020vvc} and overviews of new standards~\cite{sullivan2012hevc,bross2021vvc,bross2021developments} measure codecs and tools relative to each other, and an audit of learned image compression showed that protocol details can reverse the ranking of methods and that small gains need per-image rather than aggregate evidence~\cite{fu2026licaudit}. None of these works bounds the remaining redundancy of a complete entropy coding design by exact replay or separates the achievable headroom from oracle artifacts.

\section{AV2 Entropy Coding in Brief}\label{sec:av2}

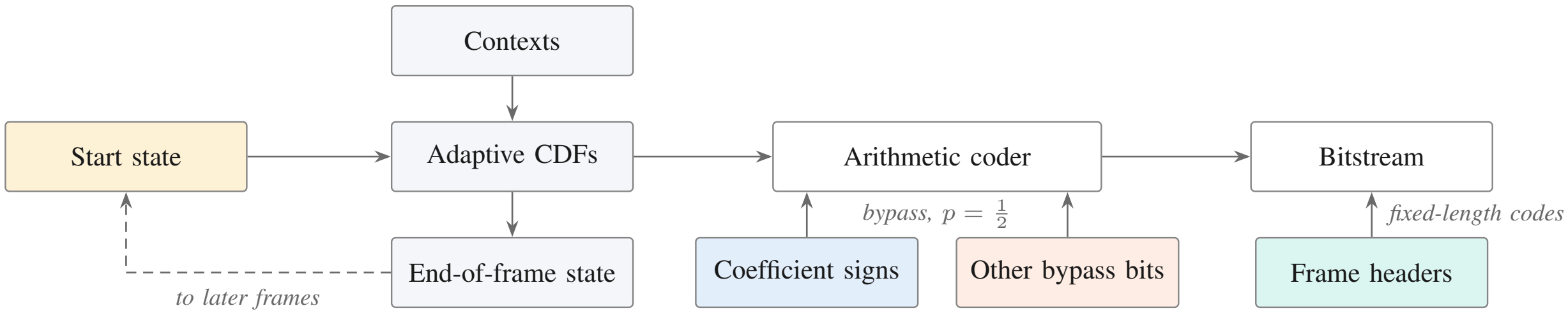
\begin{figure*}[t]
\centering
\begin{tikzpicture}[
  font=\footnotesize, >={Stealth[length=1.7mm, width=1.25mm]},
  blk/.style={draw=cInkII!80, line width=0.45pt, rounded corners=1.2pt, minimum height=7.2mm,
              minimum width=25mm, align=center, fill=white, text=cInk},
  arr/.style={->, draw=cInk!65, line width=0.5pt},
  note/.style={font=\scriptsize\itshape, text=cInkII}]
\node[blk, fill=cYellow!16]                     (start) at (0,0)        {Start state};
\node[blk, fill=cPanel]                         (ctx)   at (40mm,12mm)  {Contexts};
\node[blk, fill=cPanel]                         (cdf)   at (40mm,0)     {Adaptive CDFs};
\node[blk, fill=cPanel]                         (store) at (40mm,-12mm) {End-of-frame state};
\node[blk, minimum width=34mm]                  (ac)    at (84mm,0)     {Arithmetic coder};
\node[blk, minimum width=23mm, fill=cBlue!13]   (sign)  at (70.5mm,-12mm) {Coefficient signs};
\node[blk, minimum width=23mm, fill=cOrange!13] (byp)   at (97.5mm,-12mm) {Other bypass bits};
\node[blk]                                      (bs)    at (129mm,0)    {Bitstream};
\node[blk, minimum width=24mm, fill=cAqua!14]   (hdr)   at (129mm,-12mm) {Frame headers};
\draw[arr] (start) -- (cdf);
\draw[arr] (ctx) -- (cdf);
\draw[arr] (cdf) -- (ac);
\draw[arr] (cdf) -- (store);
\draw[arr] (sign.north) -- (sign.north |- ac.south);
\draw[arr] (byp.north) -- (byp.north |- ac.south);
\node[note] at ($(sign.north)!0.5!(byp.north) + (0,2.4mm)$) {bypass, $p = \frac12$};
\draw[arr] (ac) -- (bs);
\draw[arr] (hdr) -- node[note, right=0.6mm] {fixed-length codes} (bs);
\draw[arr, densely dashed] (store.west) -| node[note, pos=0.27, below=0.4mm] {to later frames} (start.south);
\end{tikzpicture}
\caption{Entropy coding in AV2. Adaptive symbols are coded with CDFs that start from a default or inherited state, adapt after every symbol and are stored at the end of the frame for the frames that reference it; the other bits are coded in bypass mode or as fixed-length header fields. Shaded blocks are examined in this paper: the adaptation in Section~\ref{sec:adapt}, the start state and its inheritance in Section~\ref{sec:start}, signs, bypass bits and contexts in Section~\ref{sec:signs}, and headers in Section~\ref{sec:hdr}.}
\label{fig:av2}
\end{figure*}

An AV2 bitstream is a sequence of open bitstream units (OBUs) that carry sequence headers, frame headers and tile data. Frame headers are written mostly with fixed-length codes. The tile data are coded with a multi-symbol arithmetic coder: most syntax elements as adaptive symbols, whose probabilities are tracked by CDFs, and the remaining bits in bypass mode with a probability of one half. Fig.~\ref{fig:av2} shows this structure and the parts that we examine; the specification~\cite{av2spec} and the overview in~\cite{nalci2026av2} give the details.

\subsection{Adaptive Symbols}
An adaptive symbol takes one of up to 16 values. Its context holds a 15-bit CDF $q$ that is updated after each coded symbol $x$ by exponential forgetting, $q \leftarrow q + 2^{-r}(e_x - q)$, where $e_x$ is the CDF of a point mass at $x$. The shift $r$, which sets the adaptation rate, grows with a per-context counter, so that a new context learns quickly and a mature one changes slowly. AV2 adds trained, context-dependent offsets to $r$, the probability adaptation rate adjustment (PARA)~\cite{nalci2026av2}.

\subsection{Context State Across Frames}
Key frames, and frames that do not name a primary reference frame, start from default tables: four tables, chosen by the range of the quantizer index (qindex), for the coefficient CDFs, and one table for all other CDFs. All other frames start from the CDFs that their primary reference frame stored at its end, averaged 7:1 with those of a secondary reference frame. All tiles of a frame start from the same state, and at the end of the frame the tile states are combined (with one tile, simply copied) and stored with the frame.

\subsection{Bypass Bits and Headers}
Bypass mode is used for the signs of the AC coefficients and of some chroma DC coefficients, the offset bits of the end-of-block (EOB) position, the Golomb suffixes of large levels, the index of some intra modes, the signs of motion vector differences (MVD) and a few rarer elements. Frame headers are read by a separate bit reader, outside the arithmetic coder. The multi-frame header (MFH) of AV2 can carry the frame size, the deblocking on/off flags and the segmentation parameters for several frames~\cite{av2spec}; all other header fields are sent in every frame header.

\section{Methodology}\label{sec:method}

\subsection{Exact Counterfactual Replay}
Our instrumented decoder is based on the AV2 reference software AVM~\cite{avm} (version 1.0.0, commit 966a7d7). While it decodes an anchor bitstream, it writes a trace with the value and context of every adaptive symbol, the CDF array the context belongs to, the tile and frame boundaries, and the inheritance events (which frames are the primary and secondary references, and which state is stored). The instrumentation only reads, and we check that the decoded video matches the anchor's checksum. A replay engine then runs any number of probability-model variants over the trace in a single pass (Algorithm~\ref{alg:ecr}). Variants may change the adaptation rule, the start tables, or the rules for hand-off and fusion. For the AV2 model itself, the engine compares its state with every CDF that the decoder logged at first use and at storage. We found no mismatch in any of the 1080 traces, so the replay reproduces the CDF state of AV2 exactly and every variant is evaluated on the same decisions. The rates it reports are ideal code lengths; Section~\ref{sec:valid} compares them with real encodes.

\begin{algorithm}[t]
\caption{Exact Counterfactual Replay of One Bitstream}
\label{alg:ecr}
\small
\begin{algorithmic}[1]
\Require trace of the anchor; variants $v = 0,\dots,N$ ($v=0$: AV2)
\Ensure code length $L_v$ of every variant
\State $L_v \gets 0$ for all $v$
\For{each frame in decoding order}
  \State $S_v \gets$ defaults, or the stored states of the primary and secondary references fused by the rule of $v$
  \For{each tile}
    \State $Q_v \gets S_v$ for all $v$
    \For{each logged symbol $x$ with context $c$}
      \State at the first use of $c$: check $Q_{0,c}$ against the log
      \State for all $v$: $L_v \gets L_v - \log_2 Q_{v,c}(x)$; update $Q_{v,c}$
    \EndFor
  \EndFor
  \State store the combined tile states; check $Q_0$ against the log
\EndFor
\end{algorithmic}
\end{algorithm}

Because the encoder decisions are fixed, a variant reconstructs exactly the same video as the anchor, and its BD-rate~\cite{bjontegaard2001} follows from the anchor's PSNR values and the replayed rates. As in the CTC~\cite{aomctc}, we interpolate with piecewise cubic Hermite polynomials (PCHIP) and report the weighted BD-rate $0.92\,\mathrm{BD}_Y + 0.04\,\mathrm{BD}_U + 0.04\,\mathrm{BD}_V$; since the reconstruction does not change, the metric only sets how the qindex points are weighted in the BD-rate integral, and Section~\ref{sec:combined} gives the savings per qindex. A variant's size is the anchor's size plus the change in the code length of the replayed symbols under the coder's 15-bit interval arithmetic. The anchor's decisions remain valid for every variant, so a measured gain needs no encoder change; a real coder only adds termination and byte alignment (Section~\ref{sec:valid}). An encoder that re-optimized its decisions for the new rates would usually gain more, although a heuristic rate-distortion search does not guarantee it.

\subsection{Validation Against Real Encodes}\label{sec:valid}
\begin{figure}[t]
\centering
\includegraphics[width=\columnwidth]{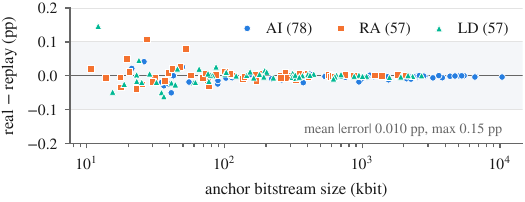}
\caption{Validation of the replay against 192 real encodes whose decisions equal the anchor's (classes A4 and A5, and two B2 sequences in AI): difference between the real bitstream size and the replay prediction, in percentage points (pp) of the anchor size. The shaded band marks $\pm 0.1$\,pp.}
\label{fig:ecr}
\end{figure}

To validate the replay we implemented one family of variants, mixtures of AV2's estimator with a second expert (Section~\ref{sec:adapt}), in the AV2 encoder and decoder, with an encoder switch that keeps every decision of the anchor, and encoded classes A4 and A5 in all configurations and two B2 sequences in AI. In 192 of 194 encodes the decoded video is bit-identical to the anchor's; in the other two a frame-level encoder decision changed, and we exclude them. For the 192 identical encodes, the real bitstream size differs from the replay prediction by 0.010 percentage points (pp) of the anchor size in the mean absolute value and by at most 0.15\,pp (Fig.~\ref{fig:ecr}). The largest relative deviation, 2.2 bytes in a bitstream of 1.5\,kB, is of the order of the byte alignment of frames and the termination of the arithmetic coder, which the replay does not model.

\subsection{Rate Measurements Outside the CDFs}
The bits that AV2 does not code with adaptive CDFs need their own measurements. We abbreviate the components that a decoder can use as H and Hs (two forms of header coding, Section~\ref{sec:hdr}), B (adaptive contexts for the bypass elements other than the AC coefficient signs), S (sign coding) and T (trained start tables).

For the headers, the decoder logs every header field with its call site, value and length, and we evaluate alternative codes field by field: static codes trained on the other contents, prediction from the header of the primary reference frame (only for fields that are read after that frame is known), and adaptive codes that restart at every sequence header. With the encoder decisions fixed, the concrete syntax of Section~\ref{sec:hdr} is evaluated by exact bit counts and the idealized codes by ideal code lengths.

For B, every bypass bit is logged with its call site, and we measure the code length of the bypass elements under an adaptive binary model with the AV2 update rule. The model has one context per call site (and per bit position for unary codes), restarts in every tile, and is used only at call sites where it shortens the bits of the other contents.

For S, the signs are predicted from the block boundary. Before the residual of a luma transform block is added, the decoder knows the prediction, the reconstructed neighbors and the magnitudes of all coefficients. Let $t$ be the difference between the reconstructed neighbors and the prediction along the boundary, and $T_i$ the boundary samples of the basis image of coefficient $i$, scaled by its dequantized magnitude. The sign that keeps the picture smooth across the boundary is the more likely one. For the first 16 nonzero coefficients in scan order, visited in the order of decreasing $\|T_i\|$, we compute $\langle t-\sum_{j} s_j T_j, T_i\rangle$, where the sum runs over the coefficients already visited, with signs $s_j$. A logistic model trained on the other contents maps this and related features to a probability. In the parse-independent variant, the decoder parses a flag that tells whether the sign equals its prediction, coded with contexts known before reconstruction (scan position and magnitude rank), and derives the sign once the prediction is available, so parsing never waits for reconstruction. For bitstreams larger than 250\,kB, the sign statistics are logged for every $n$-th transform block only, with $n$ the bitstream size divided by 250\,kB and rounded up, and the savings are scaled accordingly.

Finally, two context designs were estimated from conditional code lengths rather than replayed: mode-symbol contexts split by a property of the co-located block in the primary reference frame (skip, inter or intra, block size and mode), and EOB-class contexts split by the boundary energy of the prediction.

\subsection{Rules for an Admissible Gain}
A scheme counts only if a decoder can implement it. It must be causal; parsing must not depend on the reconstruction, unless stated otherwise; every random access point must remain decodable on its own (in AI, every frame); and nothing may be trained on the content under test. Tables, models, code books and structural choices, such as which bypass call sites receive a context and which code a header field uses, are learned on the other contents (leave-one-content-out, where different versions of the same source video count as one content); making the structural choices once for all bitstreams instead changes the reported averages by at most 0.005 percentage points. Each fold stands for the one set of tables and code books that a standard would train offline. The alternative adaptation rules are selected on one half of the source contents and reported on the other half.

\subsection{Test Conditions}
Table~\ref{tab:testset} lists the test set. Anchors were encoded with AVM at \texttt{-{}-cpu-used=0}, single-threaded, with the fixed qindex values of the CTC. AI covers all CTC classes from A2 to B2 with 15 frames. For RA and LD we encoded the first 65 frames of classes A3--A5 and the first 33 frames of the 1080p classes; to save computation, class B1 was not encoded in LD. In RA a key frame every 65 frames resets all contexts, so the first group of pictures is representative of the following ones. Twelve planned encodes, at intermediate qindex values of seven sequences, did not finish within the time limits and are excluded; one RA sequence keeps only two qindex values and drops out of the BD-rate averages, but not out of the rate changes of Section~\ref{sec:adapt}. BD-rates use all sequences with at least four qindex values, and class and configuration values are means over sequences.

\begin{table}[t]
\centering
\caption{Test Set: Sequences, Frames and Bitstreams}
\label{tab:testset}
\setlength{\tabcolsep}{4.2pt}
\begin{tabular}{lcccccc}
\toprule
Config & A2 & A3 & A4 & A5 & B1 & B2 \\
       & \scriptsize 1080p & \scriptsize 720p & \scriptsize 360p & \scriptsize 270p & \scriptsize 1080p & \scriptsize screen \\
\midrule
AI, 15 frames  & 22 & 8 & 7 & 4 & 13 & 11 \\
RA, 33/65 frames & 22 & 8 & 7 & 4 & 13 & 11 \\
LD, 33/65 frames & 22 & 8 & 7 & 4 & -- & 11 \\
\midrule
\multicolumn{7}{l}{qindex: AI 85--210, RA and LD 110--235, step 25} \\
\multicolumn{7}{l}{Bitstreams: AI 388, RA 384, LD 308; total 1080 (35\,632 frames)} \\
\bottomrule
\end{tabular}
\end{table}

\section{Analysis: Why Adaptation Leaves Little}\label{sec:theory}

We now show why a better estimator gains little within fixed contexts and why oracles overstate the start-state headroom. Consider one context with alphabet size $k$ and a memoryless source, whose symbols are i.i.d.\ with a distribution $p$ in the interior of the simplex, coded with AV2's estimator $q_{i+1} = (1-a)\,q_i + a\,e_{x_i}$, $a = 2^{-r}$, from the start $q_1$. Results are to second order in the deviation of the start from $p$, for a context that sees many more symbols than the memory length $1/a$ of the estimator. The model has a constant rate and real-valued updates; AV2's counter-driven rates, integer CDFs and probability floor, and dependence between symbols, are left to the replay. Code lengths are in bits; Section~\ref{sec:deriv} gives the derivations.

\subsection{Exponential Forgetting and Bayesian Estimation}
On such a source, exponential forgetting with rate $a$ pays an excess of about
\begin{equation}
\rho(a) \approx \frac{(k-1)\,a}{2(2-a)\ln 2}
\label{eq:excess}
\end{equation}
bits per symbol over the true distribution, because the estimate keeps fluctuating. The Bayes (Dirichlet) estimator with prior strength $n_0$ uses the schedule $a_t = 1/(n_0+t+1)$ instead and pays $\frac{k-1}{2}\log_2 \frac{n}{n_0}$ bits for $n$ symbols, plus a prior-mismatch term of about $n_0\chi^2/(2\ln 2)$, where $\chi^2 = \sum_x (p(x)-q_1(x))^2/p(x)$~\cite{kt1981,rissanen1984}. AV2's counter-driven schedule approximates this Bayes schedule in a few coarse steps, starting with step sizes that correspond to a prior strength of about 8 to 16 symbols, and then settles at a fixed tracking rate. A rate that is too fast pays (\ref{eq:excess}) on every symbol, and one that is too slow pays for the mismatch of the start. Once a trained schedule balances the two on average, only the fluctuations from context to context are left for a better rule to exploit.

A natural way to exploit them is a mixture of AV2's estimator and a faster or differently initialized one, weighted by their past performance~\cite{herbster1998tracking,willems1995ctw}. Such a mixture is never far from the better of its two members: with equal prior weights, an exact Bayesian mixture costs at most one bit per context more than the better one, and a switching (fixed-share) mixture pays an additional cost whenever the better member changes~\cite{cesabianchi2006}. When both members perform almost equally well, as they do once AV2's estimator is close to the Bayes rule, nothing compensates for this regret, and the mixture loses, as Section~\ref{sec:adapt} confirms.

\subsection{The Cold-Start Law}
\begin{proposition}[Cold start]\label{prop:cold}
Let the start differ from the source by $d$, $q_1 = p + d$, with $\sum_x d(x) = 0$. To second order in $d$, the expected extra code length is
\begin{equation}
\Delta L_{\mathrm{start}} \approx \frac{1}{\ln 2}\left[\frac{\chi^2}{2a(2-a)} - \frac{2}{3(2-a)}\sum_x \frac{d(x)}{p(x)}\right],
\label{eq:cold}
\end{equation}
with $\chi^2 = \sum_x d(x)^2/p(x)$.
\end{proposition}
The first term is the cost of the mismatch. The second term is a bonus for starts that are flatter than $p$: while the estimate is still noisy, a flatter start protects the rare symbols. Neither term grows further once a context has coded a few multiples of $1/a$ symbols; a context with fewer symbols pays less, because the sum $S$ in Section~\ref{sec:deriv} then has fewer terms. A poor start therefore costs about the same number of bits whether the context codes a hundred symbols or ten thousand. Start-state improvements matter most where few bits are spent per context, that is, at low rates and small resolutions, and Section~\ref{sec:start} finds them there.

\subsection{The Hindsight-Bias Law}
\begin{figure}[t]
\centering
\includegraphics[width=\columnwidth]{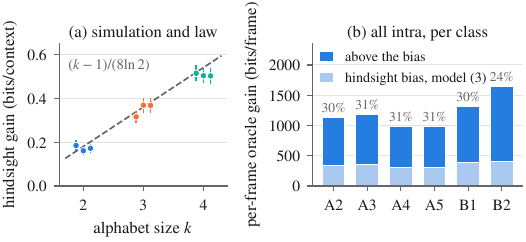}
\caption{Hindsight bias of start-state oracles. (a) Simulated gain of the hindsight-optimal start over the true start for i.i.d. sources (rates $r=4,5,6$ from left to right, 95\% intervals), compared with the law (\ref{eq:bias}). (b) Per-frame oracle gain in AI and the part that the model (\ref{eq:bias}) attributes to hindsight bias.}
\label{fig:hindsight}
\end{figure}

Oracles that fit the start CDF to the very symbols it codes are a common way to bound the headroom. The code length is convex in the start, and its minimizer over the coded symbols, $\hat q_1$, beats even the true start.
\begin{proposition}[Hindsight bias]\label{prop:bias}
Under the same assumptions, the hindsight-optimal start gains over the true start $q_1 = p$, on average,
\begin{equation}
\mathbb{E}\big[L(p) - L(\hat q_1)\big] \approx \frac{k-1}{2(2-a)^2\ln 2} \;\longrightarrow\; \frac{k-1}{8\ln 2}\ \ \text{bits}
\label{eq:bias}
\end{equation}
per context as $a \to 0$.
\end{proposition}
For a static model, the classical value is $(k-1)/(2\ln 2)$. The adaptive estimator removes about half of the influence of each early symbol on the start, because the running estimate follows the same noise, and this reduces the bias by a factor of four. A per-frame oracle therefore reports about $0.18\sum (k-1)$ bits per frame from fitting alone, summed over the contexts that the frame uses. Like Proposition~\ref{prop:cold}, (\ref{eq:bias}) is a second-order approximation: it needs many symbols per context (Section~\ref{sec:deriv}) and probabilities well above $a/2$; in simulations, rare symbols raise the bias and AV2's faster early rates lower it. The best fixed start differs from $p$ only through the $O(a)$ flattening term of (\ref{eq:cold}), so up to $O(a)$ the gain (\ref{eq:bias}) is the gain of fitting the start to the coded symbols. Fig.~\ref{fig:hindsight}(a) confirms (\ref{eq:bias}) by simulation, and Fig.~\ref{fig:hindsight}(b) uses it to attribute about 24--31\% of the per-frame oracle gain in AI to hindsight bias.

\subsection{Derivations}\label{sec:deriv}
We derive Propositions~\ref{prop:cold} and~\ref{prop:bias} for a binary source and then give the changes for $k$ symbols. Let the $x_i$ be i.i.d.\ with $P(x_i=1)=p$, $v=p(1-p)$, $\varepsilon_i = x_i - p$, $q_1 = p+d$ and $w_i=(1-a)^{i-1}$. Unrolling the update gives
\begin{equation}
q_i = p + w_i d + \eta_i,\qquad \eta_i = a\sum_{j<i}(1-a)^{i-1-j}\varepsilon_j .
\end{equation}
With the code length in nats, $L(d) = -\sum_i \big[x_i\ln q_i + (1-x_i)\ln(1-q_i)\big]$, we have
\begin{equation}
L'(d) = -\sum_i w_i\,\frac{x_i-q_i}{q_i(1-q_i)},\qquad \mathbb{E}\,L''(0) \approx \frac{S}{v},
\end{equation}
where $S=\sum_i w_i^2 = 1/(a(2-a))$ for a context that codes many more symbols than $1/a$.

\emph{Hindsight bias.} To first order, $L'(0) = -\frac{1}{v}\sum_i w_i(\varepsilon_i-\eta_i) = -\frac{1}{v}\sum_j c_j\varepsilon_j$, with
\begin{equation}
c_j = w_j - a\sum_{i>j} w_i (1-a)^{i-1-j} = \frac{w_j}{2-a}.
\end{equation}
The running estimate thus removes the fraction $(1-a)/(2-a)\approx\frac12$ of the influence of every symbol on the start. Hence $\mathbb{E}[L'(0)^2] = S/(v(2-a)^2)$. The hindsight optimum gains $L'(0)^2/(2L''(0))$ to second order, so $\mathbb{E}[L(p)-L(\hat q_1)] = 1/(2(2-a)^2)$ nats, which is (\ref{eq:bias}) for $k=2$. For a finite number $n$ of symbols, all sums run to $n$, and the second-order gain is $\sum_j c_{j,n}^2/(2S_n)$ nats with $S_n=\sum_{i\le n}w_i^2$; for $a=2^{-3},\dots,2^{-6}$ it decreases monotonically from $\frac12$ nat at $n=1$ to $1/(2(2-a)^2)$, reached for $n\approx 4/a$. For small $n$, however, the expansion itself is unreliable: for $n=1$ the exact gain is the entropy of $p$, which is far below $\frac12$ nat for a skewed source. If $a\to 0$ with $n$ fixed, $c_j\to w_j\to 1$ and the static second-order value is recovered.

\emph{Cold start.} To second order, $\mathbb{E}[L(d)-L(0)] = \mathbb{E}[L'(0)]\,d + \frac12\,\mathbb{E}[L''(0)]\,d^2$. The quadratic term equals $S d^2/(2v) = \chi^2/(2a(2-a))$, because $\chi^2 = d^2/v$ for a binary source. For the linear term we expand $1/(q_i(1-q_i)) \approx (1-(1-2p)\eta_i/v)/v$; since $\varepsilon_i$ is independent of $\eta_i$,
\begin{equation}
\mathbb{E}[L'(0)] = -\frac{1-2p}{v^2}\sum_i w_i\,\mathbb{E}[\eta_i^2],\qquad \mathbb{E}[\eta_i^2] = \frac{a v\,(1-w_i^2)}{2-a}.
\end{equation}
Summing gives $\sum_i w_i \mathbb{E}[\eta_i^2] \approx 2v/(3(2-a))$, so the linear term is $-\frac{2}{3(2-a)}\,d\,\frac{1-2p}{v} = -\frac{2}{3(2-a)}\sum_x \frac{d(x)}{p(x)}$. Dividing by $\ln 2$ gives (\ref{eq:cold}).

\emph{$k$ symbols.} The steps are the same on the $(k-1)$-dimensional tangent space of the probability simplex. The expected second derivative becomes $S\,F$ and the covariance of the gradient $(\sum_j c_j^2)\,F$, where $F$ is the Fisher information of the categorical distribution, so the trace of $F^{-1}F$ gives the factor $k-1$ in (\ref{eq:bias}). In (\ref{eq:cold}), $d^{\top}F\,d=\chi^2$, and the same expansion gives the linear term $\sum_x d(x)/p(x)$.

\begin{figure*}[t]
\centering
\includegraphics[width=\textwidth]{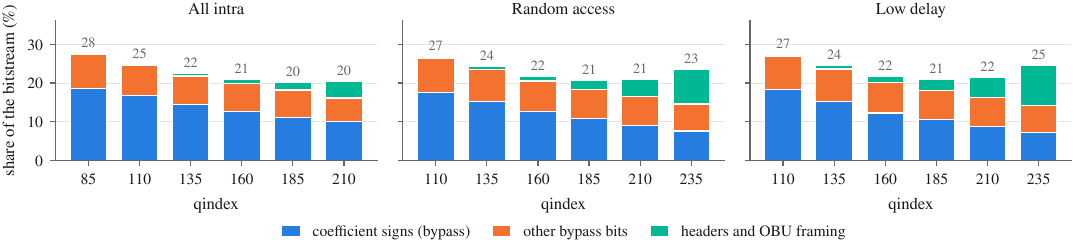}
\caption{Bits that AV2 does not code with adaptive CDFs, as a share of the bitstream, by configuration and qindex (means over all classes; the remainder are adaptive symbols). Signs dominate at high rates and headers at low rates.}
\label{fig:composition}
\end{figure*}

\section{Results}\label{sec:results}

\subsection{Where the Bits Go}
Fig.~\ref{fig:composition} and Table~\ref{tab:bits} break the bitstreams down. On average 77\% of the bits are adaptive symbols. One fifth is coded in bypass mode, and the coefficient signs alone take 12--14\%, more than any single CDF array. The bypass share shrinks as the rate decreases, from about 27\% at the highest rates to 14--16\% at the lowest, while the header share grows. Headers are small on average but not in small, low-rate streams: at qindex 235 they take 31.5\% of the RA and 32.7\% of the LD streams of class A5, and about 21\% in class A4. A frame header costs between 130 and 800 bits, regardless of the picture size.

\begin{table}[t]
\centering
\caption{Composition of the Bitstreams (Means Over Bitstreams)}
\label{tab:bits}
\setlength{\tabcolsep}{5pt}
\begin{tabular}{lrrr}
\toprule
Share of the bitstream (\%) & AI & RA & LD \\
\midrule
Adaptive (CDF-coded) symbols & 77.3 & 77.0 & 76.5 \\
Bypass: AC coefficient signs & 13.7 & 12.0 & 11.9 \\
Bypass: chroma DC signs & 0.3 & 0.2 & 0.2 \\
Bypass: EOB offset bits & 3.0 & 2.7 & 2.7 \\
Bypass: Golomb high range & 0.8 & 0.9 & 0.9 \\
Bypass: intra mode index & 1.1 & 0.6 & 0.5 \\
Bypass: MVD signs & 0.4 & 1.4 & 1.5 \\
Bypass: other & 2.0 & 2.2 & 2.1 \\
Headers and OBU framing & 1.4 & 3.0 & 3.6 \\
\bottomrule
\end{tabular}
\end{table}

\subsection{Adaptation Rate}\label{sec:adapt}
We replayed 453 alternative adaptation rules: changes of the rate schedule, change detection with fast re-learning, carry-over of evidence between frames, and three families of mixture estimators. A mixture codes each symbol with a weighted average of AV2's CDF and that of a second expert, with weights that follow the past code lengths of the two (fixed share). In UMA (universal mixture adaptation) the expert adapts faster than AV2; in PR-UMA (prior-robust UMA) it learns with the Bayes schedule and a weak prior; HPR-UMA additionally starts the expert of a context without inherited evidence from the mean drift that the other contexts of its CDF array have learned in the tile. All three lose 0.03--0.09\% (Table~\ref{tab:adapt}), and the real encodes of HPR-UMA confirm the loss. Classical rules also lose: AV1-style adaptation within AV2's contexts (rate rule, counter reset and single-reference start) costs 0.36--0.42\%, of which the rate rule alone accounts for 0.35--0.37\%, and the best fixed rate, Bayes (KT) schedule and equal-weight two-rate average (VVC-style) cost 0.76--1.03\%, 0.33--0.48\% and 0.07--0.08\%. With the sequences split into two halves by source content, the rule with the lowest mean rate change on the first half (74 sequence--configuration pairs, 24 contents), a PR-UMA setting, saves 0.025\% there but loses 0.005\% on the second half (108 pairs, 31 contents; 95\% interval over contents $-0.008\%$ to $+0.017\%$); none of the 453 rules saves anything on the second half. Coding every content with the rule that is best on all other contents gives $+0.002\%$ ($-0.009\%$ to $+0.012\%$), so a rule selected from data saves at most about 0.01\% on new content.

The hindsight oracles explain this result. Choosing the best rate offset for every frame and group of syntax elements, without paying for the choice, saves only 0.06--0.12\% of the adaptive code length, and a rough signaling cost turns this into a loss. A piecewise-stationary oracle that knows where the statistics change beats AV2 by at most 0.12\%, and the best stationary Bayes estimator is 0.4--0.6\% worse than AV2. The trained rate schedule of AV2 is already close to what the causal rules we tested can reach within its contexts, and mixtures mainly add their regret.

\begin{table}[t]
\centering
\caption{Adaptation Rules: Replay, Real Encodes and Oracles}
\label{tab:adapt}
\setlength{\tabcolsep}{4.5pt}
\begin{tabular}{lrrr}
\toprule
BD-rate (\%), negative = saving & AI & RA & LD \\
\midrule
UMA (fast expert) & $+0.05$ & $+0.05$ & $+0.06$ \\
PR-UMA (Bayes expert, weak prior) & $+0.06$ & $+0.05$ & $+0.09$ \\
HPR-UMA (+ prior transfer in the array) & $+0.05$ & $+0.03$ & $+0.06$ \\
HPR-UMA, real encodes (A4, A5) & $+0.12$ & $+0.06$ & $+0.06$ \\
\midrule
AV1-style adaptation & $+0.36$ & $+0.38$ & $+0.42$ \\
Best fixed rate ($r = 4, \ldots, 7$) & $+0.76$ & $+0.96$ & $+1.03$ \\
Best Bayes (KT) schedule & $+0.47$ & $+0.48$ & $+0.33$ \\
Best two-rate average (VVC-style) & $+0.07$ & $+0.07$ & $+0.08$ \\
\midrule
\multicolumn{4}{l}{Oracles, classes A3--A5 (\% of the adaptive code length)} \\
Rate offset per frame and group, free & $-0.07$ & $-0.12$ & $-0.06$ \\
\quad with signaling cost & $+0.07$ & $+0.64$ & $+1.13$ \\
Piecewise-stationary oracle & $+0.19$ & $-0.03$ & $-0.12$ \\
Best stationary Bayes estimator & $+0.57$ & $+0.41$ & $+0.41$ \\
\bottomrule
\end{tabular}\\[0.5mm]
\parbox{\columnwidth}{\scriptsize Oracles on the 332 bitstreams of A3--A5; real encodes keep the anchor's decisions.}
\end{table}

\subsection{Start State and Inheritance}\label{sec:start}
Table~\ref{tab:start} evaluates the start state and the inheritance of the context state between frames. Inheritance is worth a lot: starting every frame from AV2's defaults costs 1.60\% in RA and 2.52\% in LD, and trained tables reduce this loss only to 1.19\% and 1.69\%. How the inherited state is formed hardly matters, however. Storing smoothed statistics instead of the end state, fusing the two references with other weights or according to their evidence, or letting the first inter frame start from the key frame's state changes the rate by $-0.01\%$ to $+0.14\%$; AV2's 7:1 fusion of the end states is as good as any alternative we tried.

Where frames start from the defaults (every frame in AI, the key frames in RA and LD), the per-frame oracle suggests a saving of 1.60\% in AI. Two effects reduce this figure: (\ref{eq:bias}) attributes about 24--31\% of the oracle gain to hindsight bias (Fig.~\ref{fig:hindsight}), and most of the remainder is specific to the content and cannot be anticipated by a table. Tables trained on the other contents for the qindex of the frame (normalized for the bit depth) recover 0.17\%, 0.10\% and 0.17\%; letting the encoder pick one of several tables trained for different content classes, with 3 bits per sequence, adds 0.03--0.04\%. As the cold-start law predicts, the gain grows with qindex, from 0.01\% of the bitstream at the lowest qindex to 0.46--0.76\% at the highest, and it is largest for the small classes (0.52\% BD-rate in AI A5).

\begin{table}[t]
\centering
\caption{Start State and Inheritance (Exact Replay, 1080 Bitstreams)}
\label{tab:start}
\setlength{\tabcolsep}{4.5pt}
\begin{tabular}{lrrr}
\toprule
BD-rate (\%), negative = saving & AI & RA & LD \\
\midrule
\multicolumn{4}{l}{Start of frames without inheritance} \\
Per-frame oracle (hindsight) & $-1.60$ & $-0.56$ & $-0.22$ \\
Per-sequence oracle (hindsight) & $-0.75$ & $-0.56$ & $-0.22$ \\
Trained tables by qindex (T) & $-0.17$ & $-0.10$ & $-0.17$ \\
\quad + table signaled per sequence & $-0.21$ & $-0.13$ & $-0.20$ \\
\midrule
\multicolumn{4}{l}{Inheritance between frames} \\
No inheritance, AV2 defaults & -- & $+1.60$ & $+2.52$ \\
No inheritance, trained tables & -- & $+1.19$ & $+1.69$ \\
Hindsight start for every frame & -- & $-3.20$ & $-4.21$ \\
Best hand-off rule (smoothed statistics) & -- & $-0.01$ & $-0.01$ \\
Primary reference only (no 7:1 fusion) & -- & $+0.01$ & $+0.02$ \\
First inter frame takes key-frame CDFs & -- & $+0.06$ & $+0.14$ \\
\bottomrule
\end{tabular}\\[0.5mm]
\parbox{\columnwidth}{\scriptsize In RA and LD the key frame is the only frame without inheritance, so the per-frame and per-sequence oracles coincide.}
\end{table}

\subsection{Signs, Bypass Elements and Contexts}\label{sec:signs}
For the first 16 nonzero coefficients of the luma blocks, boundary-aware prediction gets 57--58\% of the signs right. Coded with the probabilities of the logistic model, a sign then costs 0.974--0.980 bits instead of one, or 0.982--0.985 bits when parsing may not depend on the reconstruction. Because signs are so numerous, this small saving per sign is worth 0.14--0.15\% BD-rate in the parse-independent form and 0.19--0.21\% with reconstruction-dependent contexts. Most of the predictive power comes from a few large, low-frequency coefficients in smooth blocks, as in sign prediction for the successors of HEVC~\cite{henry2016signpred}; most signs remain close to a fair coin.

Among the other bypass elements, only a few profit from an adaptive context: the Golomb suffixes of large levels, some mode indices, palette colors and partition types. EOB offset bits and MVD signs are essentially incompressible, as an adaptive context changes their length by less than 1\%. Together, the selected elements (B) save 0.03--0.06\% BD-rate, and up to 0.23\% for screen content (B2), where palette and intra block copy produce skewed bypass statistics.

We also tested two ideas for new contexts. Splitting the contexts of the EOB class by the boundary energy of the prediction does not pay ($-0.02\%$ in AI, $+0.02\%$ to $+0.03\%$ in RA and LD). Temporal contexts, which split mode symbols such as the partition and skip flags by the co-located block of the primary reference frame, are estimated at 0.10\% in RA and 0.16\% in LD.

\subsection{Headers}\label{sec:hdr}
Table~\ref{tab:hdr} lists the header schemes, each with one choice of code per field, made on the other contents. Static per-field codes trained on the other contents save 0.07\% in AI, 0.41\% in RA and 0.52\% in LD. Predicting a field from the header of the primary reference frame, where the parse order allows it, raises the saving in RA and LD to 0.47\% and 0.61\%. Adaptive per-field codes, combined with the static codes, save the most, 0.59\% in RA and 0.78\% in LD; we call this idealized scheme H. Its codes, for the value of a field or for a flag that repeats the previous value, adapt from frame to frame and restart at every sequence header, so a decoder could no longer skip a frame that no other frame references. AV2's multi-frame header could carry only about five of these bits per frame (the deblocking flags and the segmentation), so most of this redundancy is out of reach of the current syntax.

Part of the redundancy comes from fields that never change under the CTC, which a code trained on CTC bitstreams learns to send almost for free; these fields account for 0.34\% of the RA and 0.40\% of the LD stream size. We therefore also evaluate a concrete syntax, Hs, that works for any encoder settings: fields fixed by the encoder configuration are sent once per sequence header, with one flag per field; two flags per frame indicate that two groups of fields equal those of the primary reference frame; the other fields use per-field Huffman codes with an escape; and base\_qindex is coded as the difference from that of the first reference frame. Hs needs no state beyond the sequence header and the headers of reference frames. It saves 0.34\% in RA and 0.47\% in LD, and we use it for the headline numbers.

\begin{table}[t]
\centering
\caption{Header Coding}
\label{tab:hdr}
\setlength{\tabcolsep}{4.2pt}
\begin{tabular}{lrrr}
\toprule
BD-rate (\%), negative = saving & AI & RA & LD \\
\midrule
\multicolumn{4}{l}{Idealized per-field codes (ideal code lengths)} \\
Static codes (other contents) & $-0.07$ & $-0.41$ & $-0.52$ \\
Static codes or primary-reference prediction & $-0.07$ & $-0.47$ & $-0.61$ \\
Static or adaptive codes (H) & $-0.06$ & $-0.59$ & $-0.78$ \\
\midrule
\multicolumn{4}{l}{Concrete syntax (exact bit counts)} \\
Two inheritance flags + Huffman codes & $-0.01$ & $-0.14$ & $-0.22$ \\
\quad + fixed fields in the sequence header & $-0.01$ & $-0.32$ & $-0.45$ \\
\quad + base\_qindex difference (Hs) & $-0.01$ & $-0.34$ & $-0.47$ \\
\bottomrule
\end{tabular}
\end{table}

\begin{table}[h]
\centering
\caption{BD-Rate (\%) of the Admissible Components and Their Combination}
\label{tab:main}
\setlength{\tabcolsep}{2.9pt}
\footnotesize
\begin{tabular}{llrrrrrrr}
\toprule
 & Class & H & Hs & B & S & T & Total & Total\textsubscript{Hs} \\
\midrule
\multirow{7}{*}{AI} & A2 & $-0.04$ & $-0.01$ & $-0.02$ & $-0.21$ & $-0.07$ & $-0.35$ & $-0.31$ \\
 & A3 & $-0.05$ & $-0.01$ & $0.00$ & $-0.18$ & $-0.24$ & $-0.46$ & $-0.43$ \\
 & A4 & $-0.12$ & $-0.01$ & $-0.03$ & $-0.13$ & $-0.18$ & $-0.46$ & $-0.36$ \\
 & A5 & $-0.09$ & $-0.02$ & $+0.01$ & $-0.08$ & $-0.52$ & $-0.68$ & $-0.61$ \\
 & B1 & $-0.04$ & $-0.01$ & $-0.05$ & $-0.10$ & $-0.09$ & $-0.29$ & $-0.26$ \\
 & B2 & $-0.06$ & $-0.01$ & $-0.23$ & $-0.08$ & $-0.24$ & $-0.61$ & $-0.56$ \\
 & \textbf{All} & $\mathbf{-0.06}$ & $\mathbf{-0.01}$ & $\mathbf{-0.06}$ & $\mathbf{-0.15}$ & $\mathbf{-0.17}$ & $\mathbf{-0.43}$ & $\mathbf{-0.38}$ \\
\midrule
\multirow{7}{*}{RA} & A2 & $-0.34$ & $-0.19$ & $-0.01$ & $-0.21$ & $-0.07$ & $-0.62$ & $-0.47$ \\
 & A3 & $-0.83$ & $-0.49$ & $0.00$ & $-0.16$ & $-0.14$ & $-1.13$ & $-0.79$ \\
 & A4 & $-1.52$ & $-0.91$ & $-0.03$ & $-0.12$ & $-0.10$ & $-1.78$ & $-1.16$ \\
 & A5 & $-1.73$ & $-1.05$ & $0.00$ & $-0.04$ & $-0.24$ & $-2.01$ & $-1.33$ \\
 & B1 & $-0.25$ & $-0.14$ & $-0.03$ & $-0.09$ & $-0.08$ & $-0.45$ & $-0.34$ \\
 & B2 & $-0.41$ & $-0.23$ & $-0.19$ & $-0.08$ & $-0.12$ & $-0.80$ & $-0.62$ \\
 & \textbf{All} & $\mathbf{-0.59}$ & $\mathbf{-0.34}$ & $\mathbf{-0.04}$ & $\mathbf{-0.14}$ & $\mathbf{-0.10}$ & $\mathbf{-0.88}$ & $\mathbf{-0.63}$ \\
\midrule
\multirow{6}{*}{LD} & A2 & $-0.34$ & $-0.20$ & $+0.01$ & $-0.23$ & $-0.18$ & $-0.74$ & $-0.60$ \\
 & A3 & $-1.09$ & $-0.64$ & $0.00$ & $-0.14$ & $-0.22$ & $-1.44$ & $-1.00$ \\
 & A4 & $-1.65$ & $-1.02$ & $-0.04$ & $-0.10$ & $-0.09$ & $-1.88$ & $-1.25$ \\
 & A5 & $-2.05$ & $-1.28$ & $0.00$ & $-0.03$ & $-0.27$ & $-2.34$ & $-1.58$ \\
 & B2 & $-0.43$ & $-0.25$ & $-0.17$ & $-0.07$ & $-0.15$ & $-0.82$ & $-0.65$ \\
 & \textbf{All} & $\mathbf{-0.78}$ & $\mathbf{-0.47}$ & $\mathbf{-0.03}$ & $\mathbf{-0.15}$ & $\mathbf{-0.17}$ & $\mathbf{-1.14}$ & $\mathbf{-0.83}$ \\
\bottomrule
\end{tabular}\\[0.5mm]
\parbox{\columnwidth}{\scriptsize H: idealized header codes (static or adaptive); Hs: concrete header syntax; B: adaptive contexts for bypass elements other than the AC signs; S: parse-independent sign coding; T: trained start tables. Total: H, B, S and T together; Total\textsubscript{Hs}: Hs, B, S and T together.}
\end{table}

\begin{figure*}[h]
\centering
\includegraphics[width=0.97\textwidth]{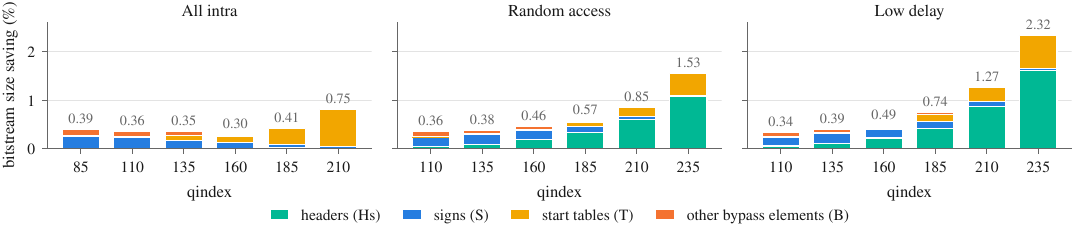}
\caption{Bitstream size saving of the combined tools with the concrete header syntax (Hs, S, T and B) by configuration and qindex, as means over all bitstreams. The numbers above the bars are the net totals; the small losses of B at the highest qindex (at most 0.06\%) are included in them but not drawn.}
\label{fig:qp}
\end{figure*}

\subsection{Combined Gains}\label{sec:combined}
\begin{figure}[!th]
\centering
\includegraphics[width=\columnwidth]{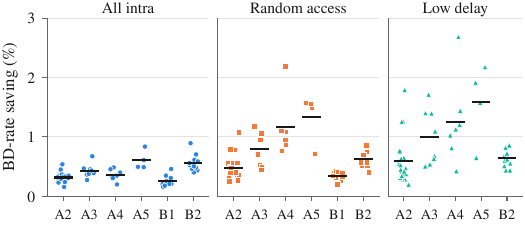}
\caption{BD-rate saving of the combined tools with the concrete header syntax (Total\textsubscript{Hs} in Table~\ref{tab:main}) for every test sequence, by configuration and class. Markers are sequences and horizontal bars are class means. Every sequence gains; the largest gains are in the low-resolution classes under RA and LD, where headers weigh most.}
\label{fig:seq}
\end{figure}

Table~\ref{tab:main} combines the admissible components. They act on disjoint sets of bits (header bits, bypass bits other than the AC signs, AC sign bits, and adaptive symbols near the start of a frame), so their savings in code length add within each bitstream. With the concrete header syntax Hs, the combination saves 0.38\% in AI, 0.63\% in RA and 0.83\% in LD. Fig.~\ref{fig:qp} shows how the gain moves with the operating point. Signs dominate at high rates, and headers and start tables at low rates, where the combination with Hs saves 0.75\% (AI), 1.53\% (RA) and 2.32\% (LD) of the bitstream. Small gains need per-sequence evidence~\cite{fu2026licaudit}, so we also give 95\% bootstrap intervals over source contents, $[0.34, 0.42]$, $[0.54, 0.73]$ and $[0.70, 0.99]$. Every sequence gains (Fig.~\ref{fig:seq}), between 0.16\% and 0.89\% in AI, 0.20\% and 2.19\% in RA, and 0.20\% and 2.69\% in LD, and the bootstrap intervals of the individual components exclude zero in every configuration; the smallest, B in LD, is $[0.01, 0.06]\%$. With the idealized header codes H, the totals rise to 0.43\%, 0.88\% and 1.14\%, and the estimated temporal contexts would add 0.10\% (RA) and 0.16\% (LD).

\subsection{Complexity and Throughput}
None of the tools changes the arithmetic coder. Header coding adds a few table look-ups per frame. Start tables add memory: about ten CDF sets at qindex steps of 25, where AV2 stores four sets of coefficient CDFs and one of other CDFs; they can be limited to the arrays that benefit most. The bypass contexts turn bypass reads into adaptive binary reads at 22 call sites, most of them once per block or less (the Golomb suffixes, which can occur per coefficient, make up less than 1\% of the bits). Adaptive bins cannot be decoded in groups as easily as bypass bins, which matters for hardware that reads several bypass bits per cycle. Sign coding is the only tool with work per coefficient. In the parse-independent form, parsing stays independent of the reconstruction, although each predicted sign adds a context read and a probability update to the arithmetic decoder. The sign itself is resolved in the reconstruction path with one inner product of length $2N$ and one update of the boundary discontinuity, about $4N$ multiply-accumulate operations per predicted sign in an $N\times N$ block, without the joint evaluation of sign hypotheses in~\cite{coban2021ecm}. This adds latency between the prediction and the inverse transform, which a hardware design has to absorb.

\section{Discussion}\label{sec:discussion}

\subsection{Guidance for AV2 Extensions and Future Codecs}
Syntax changes cannot enter AV2 version~1.0, so the tools in this paper are meant for extensions, profiles, a future AV3, and proposals for the codecs beyond VVC. The results suggest five priorities. First, for AV2's contexts the adaptation rules and hand-off rules we tested leave almost nothing to gain and the start state little, so new work here should be compared with AV2 on held-out data rather than with oracle bounds. Probability estimation in AV2 is mature; what remains lies mainly in how the syntax is represented, as in the headers and signs, and possibly in richer contexts, which this study tested in only two cases. Second, per-frame oracle bounds should be corrected for hindsight bias before they are read as headroom. Third, at low rates the frame header is the largest inefficiency: sending the fields fixed by the encoder configuration once per sequence and predicting others from the header of a reference frame saves 0.34\% (RA) and 0.47\% (LD) in our concrete syntax, and adaptive field codes save up to 0.59\% and 0.78\%. Fourth, coefficient signs are the largest block of unmodeled bits, and stronger predictors, for example joint hypotheses over several signs, are the most promising source of new gains in the residual. Finally, operating-point-aware start tables are a cheap addition worth 0.1--0.2\%, and up to 0.5\% for small pictures.

\subsection{Exact Replay as an Evaluator for Automated Tool Discovery}
Automated discovery systems that pair large language models or reinforcement learning with program search, such as FunSearch~\cite{romeraparedes2024funsearch}, AlphaDev~\cite{mankowitz2023alphadev} and AlphaEvolve~\cite{novikov2025alphaevolve}, rely on an evaluator that is cheap, deterministic and hard to game. The replay is a candidate for this role: it scores a candidate in about 4 core-minutes over all 1080 bitstreams (re-encoding them took 15\,600 core-hours), it is exact in the context state and deterministic, and its rate predictions agree with real encodes (Section~\ref{sec:valid}). A search over thousands of candidates on the same data overstates its best scores, as Section~\ref{sec:adapt} shows, so held-out contents and real encodes of the finalists remain necessary. Tools that change the reconstruction, such as transforms or in-loop filters, would need a decision-locked evaluation that recomputes everything downstream, which we leave to future work.

\subsection{Application to VVC and Other Codecs}
In VVC (H.266), CABAC tracks each context with two exponential-forgetting estimators of different rates, initialized by linear functions of the QP~\cite{schwarz2021vvc}; a trace of bins, contexts and slice boundaries should suffice to replay them exactly, and the derivations of Propositions~\ref{prop:cold} and~\ref{prop:bias} should carry over with constants that follow from the two rates. The header and sign analyses carry over to VVC's parameter sets and picture headers~\cite{wang2021hls} and to the sign prediction of the enhanced compression model~\cite{coban2021ecm}.

\subsection{Limitations}
Our results rest on fixed encoder decisions; an encoder that optimized its decisions for the new rates could gain more. The sign and bypass results are ideal code lengths of adaptive models, the temporal-context gain is an estimate, and the new tools have not been implemented in the AV2 reference software, so decoder run times were not measured. The audit tests only two context designs and does not explore the full space of contexts, where learned models may find more. The test set covers the CTC classes A2 to B2 but not the 4K class A1 and, in LD, not class B1; RA and LD use the first 33 or 65 frames. In LD, longer sequences would reduce the share of the first frames, and with it the gain of the start tables; in RA, the key frame every 65 frames keeps this share. Hs relies on fields that the encoder configuration keeps fixed, so encoders that change more fields per frame, for example with rate control, would gain less.

\section{Conclusion}\label{sec:conclusion}
We measured where AV2's entropy coding can still improve by replaying its context-state evolution exactly on 1080 CTC bitstreams. For AV2's contexts, the adaptation rule and the hand-off of context state between frames are close to saturation for the rules we tested: an adaptation rule selected from 453 alternatives gives no measurable rate reduction on held-out source contents, AV1-style adaptation loses 0.36--0.42\%, and trained start tables recover 0.10--0.17\%, in line with the cold-start and hindsight-bias laws derived here. Most of the redundancy we identified lies in bypass-coded coefficient signs and in frame headers. At fixed encoder decisions, causal, parse-independent tools are estimated to save 0.38\% (AI), 0.63\% (RA) and 0.83\% (LD) BD-rate with a concrete header syntax, and up to 2.7\% on low-resolution sequences. The replay tools and the per-bitstream results will be released as an evaluator for future proposals.

\bibliographystyle{IEEEtran}
\bibliography{refs}

\begin{thebibliography}{10}
\providecommand{\url}[1]{#1}
\csname url@samestyle\endcsname
\providecommand{\newblock}{\relax}
\providecommand{\bibinfo}[2]{#2}
\providecommand{\BIBentrySTDinterwordspacing}{\spaceskip=0pt\relax}
\providecommand{\BIBentryALTinterwordstretchfactor}{4}
\providecommand{\BIBentryALTinterwordspacing}{\spaceskip=\fontdimen2\font plus
\BIBentryALTinterwordstretchfactor\fontdimen3\font minus
  \fontdimen4\font\relax}
\providecommand{\BIBforeignlanguage}[2]{{%
\expandafter\ifx\csname l@#1\endcsname\relax
\typeout{** WARNING: IEEEtran.bst: No hyphenation pattern has been}%
\typeout{** loaded for the language `#1'. Using the pattern for}%
\typeout{** the default language instead.}%
\else
\language=\csname l@#1\endcsname
\fi
#2}}
\providecommand{\BIBdecl}{\relax}
\BIBdecl

\bibitem{marpe2003cabac}
D.~Marpe, H.~Schwarz, and T.~Wiegand, ``Context-based adaptive binary
  arithmetic coding in the {H.264/AVC} video compression standard,'' \emph{IEEE
  Trans. Circuits Syst. Video Technol.}, vol.~13, no.~7, pp. 620--636, Jul.
  2003.

\bibitem{sze2012cabac}
V.~Sze and M.~Budagavi, ``High throughput {CABAC} entropy coding in {HEVC},''
  \emph{IEEE Trans. Circuits Syst. Video Technol.}, vol.~22, no.~12, pp.
  1778--1791, Dec. 2012.

\bibitem{sole2012coef}
J.~Sole \emph{et~al.}, ``Transform coefficient coding in {HEVC},'' \emph{IEEE
  Trans. Circuits Syst. Video Technol.}, vol.~22, no.~12, pp. 1765--1777, Dec.
  2012.

\bibitem{sze2014hevcentropy}
V.~Sze and D.~Marpe, ``Entropy coding in {HEVC},'' in \emph{High Efficiency
  Video Coding ({HEVC}): Algorithms and Architectures}, V.~Sze, M.~Budagavi,
  and G.~J. Sullivan, Eds.\hskip 1em plus 0.5em minus 0.4em\relax Cham,
  Switzerland: Springer, 2014, pp. 209--274.

\bibitem{schwarz2021vvc}
H.~Schwarz \emph{et~al.}, ``Quantization and entropy coding in the {Versatile
  Video Coding (VVC)} standard,'' \emph{IEEE Trans. Circuits Syst. Video
  Technol.}, vol.~31, no.~10, pp. 3891--3906, Oct. 2021.

\bibitem{alshin2013prob}
A.~Alshin, E.~Alshina, and J.~Park, ``High precision probability estimation for
  {CABAC},'' in \emph{Proc. IEEE Vis. Commun. Image Process. (VCIP)}, 2013, pp.
  1--6.

\bibitem{mukherjee2013vp9}
D.~Mukherjee \emph{et~al.}, ``The latest open-source video codec {VP9}---{An}
  overview and preliminary results,'' in \emph{Proc. Picture Coding Symp.
  (PCS)}, 2013, pp. 390--393.

\bibitem{valin2016daala}
J.-M. Valin \emph{et~al.}, ``Daala: {Building} a next-generation video codec
  from unconventional technology,'' in \emph{Proc. IEEE Int. Workshop
  Multimedia Signal Process. (MMSP)}, 2016, pp. 1--6.

\bibitem{derivaz2019av1spec}
P.~de~Rivaz and J.~Haughton, ``{AV1} bitstream \& decoding process
  specification,'' Alliance for Open Media, 2019.

\bibitem{han2021av1}
J.~Han \emph{et~al.}, ``A technical overview of {AV1},'' \emph{Proc. IEEE},
  vol. 109, no.~9, pp. 1435--1462, Sep. 2021.

\bibitem{av2spec}
{Alliance for Open Media}, ``{AV2} bitstream \& decoding process specification,
  version 1.0.0,'' [Online]. Available: \url{https://av2.aomedia.org/v1.0.0/},
  2026.

\bibitem{nalci2026av2}
A.~Nalci \emph{et~al.}, ``Transform and entropy coding in {AV2},''
  arXiv:2601.02712, 2026.

\bibitem{itu2026cfp}
{ITU}, ``Beyond {VVC}: {Call} for proposals on future video coding,'' ITU News,
  [Online]. Available:
  \url{https://www.itu.int/hub/2026/07/beyond-vvc-call-for-proposals-on-future-video-coding/},
  Jul. 2026.

\bibitem{ohm2012comparison}
J.-R. Ohm, G.~J. Sullivan, H.~Schwarz, T.~K. Tan, and T.~Wiegand, ``Comparison
  of the coding efficiency of video coding standards---{Including} {High
  Efficiency Video Coding (HEVC)},'' \emph{IEEE Trans. Circuits Syst. Video
  Technol.}, vol.~22, no.~12, pp. 1669--1684, Dec. 2012.

\bibitem{grois2016comparison}
D.~Grois, T.~Nguyen, and D.~Marpe, ``Coding efficiency comparison of {AV1/VP9},
  {H.265/MPEG-HEVC}, and {H.264/MPEG-AVC} encoders,'' in \emph{Proc. Picture
  Coding Symp. (PCS)}, 2016, pp. 1--5.

\bibitem{laude2019comparison}
T.~Laude, Y.~G. Adhisantoso, J.~Voges, M.~Munderloh, and J.~Ostermann, ``A
  comprehensive video codec comparison,'' \emph{APSIPA Trans. Signal Inf.
  Process.}, vol.~8, p. e30, 2019.

\bibitem{aomctc}
X.~Zhao \emph{et~al.}, ``{AOM} common test conditions v8.0,'' Alliance for Open
  Media, Codec Working Group, Doc. CWG-F384o. [Online]. Available:
  \url{https://aomedia.org/docs/CWG-F384o_AV2_CTC_v8.pdf}, Oct. 2025.

\bibitem{shannon1948}
C.~E. Shannon, ``A mathematical theory of communication,'' \emph{Bell Syst.
  Tech. J.}, vol.~27, pp. 379--423, 623--656, 1948.

\bibitem{rissanen1979arith}
J.~Rissanen and G.~G. Langdon, ``Arithmetic coding,'' \emph{IBM J. Res.
  Develop.}, vol.~23, no.~2, pp. 149--162, Mar. 1979.

\bibitem{witten1987arith}
I.~H. Witten, R.~M. Neal, and J.~G. Cleary, ``Arithmetic coding for data
  compression,'' \emph{Commun. ACM}, vol.~30, no.~6, pp. 520--540, Jun. 1987.

\bibitem{moffat1998arith}
A.~Moffat, R.~M. Neal, and I.~H. Witten, ``Arithmetic coding revisited,''
  \emph{ACM Trans. Inf. Syst.}, vol.~16, no.~3, pp. 256--294, Jul. 1998.

\bibitem{huffman1952}
D.~A. Huffman, ``A method for the construction of minimum-redundancy codes,''
  \emph{Proc. IRE}, vol.~40, no.~9, pp. 1098--1101, Sep. 1952.

\bibitem{pennebaker1988qcoder}
W.~B. Pennebaker, J.~L. Mitchell, G.~G. Langdon, and R.~B. Arps, ``An overview
  of the basic principles of the {Q-Coder} adaptive binary arithmetic coder,''
  \emph{IBM J. Res. Develop.}, vol.~32, no.~6, pp. 717--726, Nov. 1988.

\bibitem{wu1997calic}
X.~Wu and N.~Memon, ``Context-based, adaptive, lossless image coding,''
  \emph{IEEE Trans. Commun.}, vol.~45, no.~4, pp. 437--444, Apr. 1997.

\bibitem{weinberger2000loco}
M.~J. Weinberger, G.~Seroussi, and G.~Sapiro, ``The {LOCO-I} lossless image
  compression algorithm: {Principles} and standardization into {JPEG-LS},''
  \emph{IEEE Trans. Image Process.}, vol.~9, no.~8, pp. 1309--1324, Aug. 2000.

\bibitem{taubman2000ebcot}
D.~Taubman, ``High performance scalable image compression with {EBCOT},''
  \emph{IEEE Trans. Image Process.}, vol.~9, no.~7, pp. 1158--1170, Jul. 2000.

\bibitem{cleary1984ppm}
J.~G. Cleary and I.~H. Witten, ``Data compression using adaptive coding and
  partial string matching,'' \emph{IEEE Trans. Commun.}, vol.~32, no.~4, pp.
  396--402, Apr. 1984.

\bibitem{mahoney2005mixing}
M.~V. Mahoney, ``Adaptive weighing of context models for lossless data
  compression,'' Florida Inst. Technol., Tech. Rep. CS-2005-16, 2005.

\bibitem{mattern2012mixing}
C.~Mattern, ``Mixing strategies in data compression,'' in \emph{Proc. Data
  Compression Conf. (DCC)}, 2012, pp. 337--346.

\bibitem{marpe2010pipe}
D.~Marpe, H.~Schwarz, and T.~Wiegand, ``Entropy coding in video compression
  using probability interval partitioning,'' in \emph{Proc. Picture Coding
  Symp. (PCS)}, 2010, pp. 66--69.

\bibitem{bross2021vvc}
B.~Bross \emph{et~al.}, ``Overview of the {Versatile Video Coding (VVC)}
  standard and its applications,'' \emph{IEEE Trans. Circuits Syst. Video
  Technol.}, vol.~31, no.~10, pp. 3736--3764, Oct. 2021.

\bibitem{ma2015avs2}
S.~Ma, T.~Huang, C.~Reader, and W.~Gao, ``{AVS2}? {Making} video coding smarter
  [{Standards} in a nutshell],'' \emph{IEEE Signal Process. Mag.}, vol.~32,
  no.~2, pp. 172--183, Mar. 2015.

\bibitem{zhang2019avs3}
J.~Zhang, C.~Jia, M.~Lei, S.~Wang, S.~Ma, and W.~Gao, ``Recent development of
  {AVS} video coding standard: {AVS3},'' in \emph{Proc. Picture Coding Symp.
  (PCS)}, 2019, pp. 1--5.

\bibitem{chen2018av1}
Y.~Chen \emph{et~al.}, ``An overview of core coding tools in the {AV1} video
  codec,'' in \emph{Proc. Picture Coding Symp. (PCS)}, 2018, pp. 41--45.

\bibitem{avm}
{Alliance for Open Media}, ``{AVM}: {AV2} reference software,'' [Online].
  Available: \url{https://gitlab.com/AOMediaCodec/avm}, version 1.0.0.

\bibitem{kt1981}
R.~E. Krichevsky and V.~K. Trofimov, ``The performance of universal encoding,''
  \emph{IEEE Trans. Inf. Theory}, vol.~27, no.~2, pp. 199--207, Mar. 1981.

\bibitem{rissanen1978mdl}
J.~Rissanen, ``Modeling by shortest data description,'' \emph{Automatica},
  vol.~14, no.~5, pp. 465--471, 1978.

\bibitem{rissanen1984}
------, ``Universal coding, information, prediction, and estimation,''
  \emph{IEEE Trans. Inf. Theory}, vol.~30, no.~4, pp. 629--636, Jul. 1984.

\bibitem{shtarkov1987}
Y.~M. Shtarkov, ``Universal sequential coding of single messages,''
  \emph{Probl. Inf. Transm.}, vol.~23, no.~3, pp. 175--186, 1987.

\bibitem{clarke1990bayes}
B.~S. Clarke and A.~R. Barron, ``Information-theoretic asymptotics of {Bayes}
  methods,'' \emph{IEEE Trans. Inf. Theory}, vol.~36, no.~3, pp. 453--471, May
  1990.

\bibitem{willems1995ctw}
F.~M.~J. Willems, Y.~M. Shtarkov, and T.~J. Tjalkens, ``The context-tree
  weighting method: {Basic} properties,'' \emph{IEEE Trans. Inf. Theory},
  vol.~41, no.~3, pp. 653--664, May 1995.

\bibitem{merhav1998universal}
N.~Merhav and M.~Feder, ``Universal prediction,'' \emph{IEEE Trans. Inf.
  Theory}, vol.~44, no.~6, pp. 2124--2147, Oct. 1998.

\bibitem{herbster1998tracking}
M.~Herbster and M.~K. Warmuth, ``Tracking the best expert,'' \emph{Mach.
  Learn.}, vol.~32, no.~2, pp. 151--178, 1998.

\bibitem{cesabianchi2006}
N.~Cesa-Bianchi and G.~Lugosi, \emph{Prediction, Learning, and Games}.\hskip
  1em plus 0.5em minus 0.4em\relax Cambridge, U.K.: Cambridge Univ. Press,
  2006.

\bibitem{cover2006}
T.~M. Cover and J.~A. Thomas, \emph{Elements of Information Theory},
  2nd~ed.\hskip 1em plus 0.5em minus 0.4em\relax Hoboken, NJ, USA: Wiley, 2006.

\bibitem{song2017nnac}
R.~Song, D.~Liu, H.~Li, and F.~Wu, ``Neural network-based arithmetic coding of
  intra prediction modes in {HEVC},'' in \emph{Proc. IEEE Vis. Commun. Image
  Process. (VCIP)}, 2017, pp. 1--4.

\bibitem{ma2020cnnac}
C.~Ma, D.~Liu, X.~Peng, L.~Li, and F.~Wu, ``Convolutional neural network-based
  arithmetic coding for {HEVC} intra-predicted residues,'' \emph{IEEE Trans.
  Circuits Syst. Video Technol.}, vol.~30, no.~7, pp. 1901--1916, Jul. 2020.

\bibitem{puri2017cnn}
S.~Puri, S.~Lasserre, and P.~Le~Callet, ``{CNN}-based transform index
  prediction in multiple transforms framework to assist entropy coding,'' in
  \emph{Proc. Eur. Signal Process. Conf. (EUSIPCO)}, 2017.

\bibitem{balle2018hyperprior}
J.~Ball{\'e}, D.~Minnen, S.~Singh, S.~J. Hwang, and N.~Johnston, ``Variational
  image compression with a scale hyperprior,'' in \emph{Proc. Int. Conf. Learn.
  Represent. (ICLR)}, 2018.

\bibitem{minnen2018joint}
D.~Minnen, J.~Ball{\'e}, and G.~Toderici, ``Joint autoregressive and
  hierarchical priors for learned image compression,'' in \emph{Proc. Adv.
  Neural Inf. Process. Syst. (NeurIPS)}, 2018.

\bibitem{lu2019dvc}
G.~Lu, W.~Ouyang, D.~Xu, X.~Zhang, C.~Cai, and Z.~Gao, ``{DVC}: {An} end-to-end
  deep video compression framework,'' in \emph{Proc. IEEE/CVF Conf. Comput.
  Vis. Pattern Recognit. (CVPR)}, 2019, pp. 11\,006--11\,015.

\bibitem{li2021dcvc}
J.~Li, B.~Li, and Y.~Lu, ``Deep contextual video compression,'' in \emph{Proc.
  Adv. Neural Inf. Process. Syst. (NeurIPS)}, 2021.

\bibitem{clare2011sdh}
G.~Clare, F.~Henry, and J.~Jung, ``Sign data hiding,'' Joint Collaborative Team
  on Video Coding (JCT-VC), Doc. JCTVC-G271, Geneva, Switzerland, Nov. 2011.

\bibitem{henry2016signpred}
F.~Henry and G.~Clare, ``Residual coefficient sign prediction,'' Joint Video
  Exploration Team (JVET), Doc. JVET-D0031, Chengdu, China, Oct. 2016.

\bibitem{coban2021ecm}
M.~Coban, F.~Le~L{\'e}annec, and J.~Str{\"o}m, ``Algorithm description of
  {Enhanced Compression Model} 2 ({ECM} 2),'' Joint Video Experts Team (JVET),
  Doc. JVET-W2025, Jul. 2021.

\bibitem{wenger2003h264ip}
S.~Wenger, ``{H.264/AVC} over {IP},'' \emph{IEEE Trans. Circuits Syst. Video
  Technol.}, vol.~13, no.~7, pp. 645--656, Jul. 2003.

\bibitem{sjoberg2012hls}
R.~Sj{\"o}berg \emph{et~al.}, ``Overview of {HEVC} high-level syntax and
  reference picture management,'' \emph{IEEE Trans. Circuits Syst. Video
  Technol.}, vol.~22, no.~12, pp. 1858--1870, Dec. 2012.

\bibitem{wang2021hls}
Y.-K. Wang \emph{et~al.}, ``The high-level syntax of the {Versatile Video
  Coding (VVC)} standard,'' \emph{IEEE Trans. Circuits Syst. Video Technol.},
  vol.~31, no.~10, pp. 3779--3800, Oct. 2021.

\bibitem{nguyen2018future}
T.~Nguyen and D.~Marpe, ``Future video coding technologies: {A} performance
  evaluation of {AV1}, {JEM}, {VP9}, and {HM},'' in \emph{Proc. Picture Coding
  Symp. (PCS)}, 2018.

\bibitem{bossen2012complexity}
F.~Bossen, B.~Bross, K.~S{\"u}hring, and D.~Flynn, ``{HEVC} complexity and
  implementation analysis,'' \emph{IEEE Trans. Circuits Syst. Video Technol.},
  vol.~22, no.~12, pp. 1685--1696, Dec. 2012.

\bibitem{pakdaman2020vvc}
F.~Pakdaman, M.~A. Adelimanesh, M.~Gabbouj, and M.~R. Hashemi, ``Complexity
  analysis of next-generation {VVC} encoding and decoding,'' in \emph{Proc.
  IEEE Int. Conf. Image Process. (ICIP)}, 2020.

\bibitem{sullivan2012hevc}
G.~J. Sullivan, J.-R. Ohm, W.-J. Han, and T.~Wiegand, ``Overview of the {High
  Efficiency Video Coding (HEVC)} standard,'' \emph{IEEE Trans. Circuits Syst.
  Video Technol.}, vol.~22, no.~12, pp. 1649--1668, Dec. 2012.

\bibitem{bross2021developments}
B.~Bross, J.~Chen, J.-R. Ohm, G.~J. Sullivan, and Y.-K. Wang, ``Developments in
  international video coding standardization after {AVC}, with an overview of
  {Versatile Video Coding (VVC)},'' \emph{Proc. IEEE}, vol. 109, no.~9, pp.
  1463--1493, Sep. 2021.

\bibitem{fu2026licaudit}
H.~Fu \emph{et~al.}, ``{LIC-Audit}: How comparable are reported gains in
  learned image compression?'' arXiv:2611.23419, 2026.

\bibitem{bjontegaard2001}
G.~Bj{\o}ntegaard, ``Calculation of average {PSNR} differences between
  {RD}-curves,'' ITU-T SG16/Q6 VCEG, Doc. VCEG-M33, Austin, TX, USA, Apr. 2001.

\bibitem{romeraparedes2024funsearch}
B.~Romera-Paredes \emph{et~al.}, ``Mathematical discoveries from program search
  with large language models,'' \emph{Nature}, vol. 625, pp. 468--475, 2024.

\bibitem{mankowitz2023alphadev}
D.~J. Mankowitz \emph{et~al.}, ``Faster sorting algorithms discovered using
  deep reinforcement learning,'' \emph{Nature}, vol. 618, pp. 257--263, 2023.

\bibitem{novikov2025alphaevolve}
A.~Novikov \emph{et~al.}, ``{AlphaEvolve}: {A} coding agent for scientific and
  algorithmic discovery,'' arXiv:2506.13131, 2025.

\end{thebibliography}

\end{document}